\documentclass[aps,prx,reprint,10pt,onecolumn,citeautoscript,superscriptaddress, nofootinbib]{revtex4-2}
\usepackage{preamble3}

\newif\ifshowgraytext
\showgraytextfalse

\makeatother

\begin{document}

\title{An autoformalization of Haar measure tools in quantum information using Lean}

\author{Melody Lee}
\affiliation{College of Computing, Georgia Institute of Technology}
\affiliation{Institute of Physics, Ecole Polytechnique F\'ed\'erale de Lausanne, 1015 Lausanne, Switzerland}
\author{Yanting Teng}
\affiliation{Institute of Physics, Ecole Polytechnique F\'ed\'erale de Lausanne, 1015 Lausanne, Switzerland}
\affiliation{Centre for Quantum Science and Engineering, Ecole Polytechnique F\'{e}d\'{e}rale de Lausanne (EPFL),   Lausanne, Switzerland}

\date{\today}

 \begin{abstract}
 
We present a Lean 4 library that formalizes the framework for performing integrals over Haar random unitaries. We formalize the core mathematical foundation of Schur-Weyl duality and its application to Weingarten calculus. In particular, Haar averages under conjugation by tensor powers of random unitaries admit an expansion in terms of permutation operators. These calculations involve $k!$ permutation operators acting on a tensor product space of dimension $d^k$, making higher-order calculations increasingly cumbersome to verify manually. We verify the associated trace equations for arbitrary tensor order and dimension, the standard inverse-Gram formula for $k\leq d$, and explicit expressions for the first, second, and fourth Haar moments. We demonstrate their use in quantum machine learning, classical shadows, and random quantum circuits. More broadly, \lstinline{lean-haar} is a step toward a community Lean codebase for quantum information theory involving Haar averaging.
 \end{abstract}


\maketitle

\section{Introduction}


Integrals over Haar-random unitaries arise frequently in quantum information theory, including in quantum machine learning, classical shadows, and random quantum circuits~\citep{mele2024introduction}. A standard approach to evaluating higher-order Haar moments combines Schur-Weyl duality with Weingarten calculus~\citep{watrous2018theory,mele2024introduction,Collins_2006}. Although these mathematical techniques are well established, their application often involves lengthy algebraic manipulations and tensor contractions. A formalized library of these results would allow such calculations to be rigorously verified and reused across different applications.

Interactive theorem provers such as Lean~4, Rocq, and Isabelle allow mathematical statements and their proofs to be formally checked~\citep{mouraLean4Theorem2021,bertotInteractiveTheoremProving2004,nipkow2002isabelle}. Within the Lean ecosystem, Mathlib provides extensive mathematical theory, including a construction of Haar measure, while Physlib develops foundations for the formalization of physics~\citep{mathlib2020,vandoorn2021formalizedhaarmeasure,tooby2025heplean}. Applications of Lean in physics range from tensor index notation and high-energy physics to quantum field theory and $\mathrm{SU}(5)$ model building~\citep{toobysmith2024formalizationphysicsindexnotation,tooby2025heplean,douglas2026formalizationqft,krippendorf2026physicscodescanstheorems}. Recent efforts have shown how formal verification can identify errors in existing literature and clarify assumptions in physics and quantum information theory~\citep{douglas2026axiomsphysicalreasoningcodifying,tooby-smithFormalizingStabilityTwo2026a,meiburg2025formalizationgeneralizedquantumsteins,hayashi2025generalized}.

Advances in AI-assisted theorem proving have enabled increasingly ambitious applications of \textit{autoformalization}, the automated translation
of informal mathematics into formal statements and proofs~\citep{wu2022autoformalizationlargelanguagemodels}.
Examples include work on formalizing Fermat's last theorem and sphere packing in dimension eight~\citep{anthropic2026fermatslasttheorem,hariharanProgressFormalizingSphere2026}. Existing works have also combined AI and formal methods to prove a quantum optimization conjecture, discover more efficient quantum programs, and verify resource estimates for Shor's algorithm~\citep{kol2026machineverifiedproofquantumoptimizationconjecture,shirobokov2026discoveringformallyverifiedquantum,zhang2026buildingshorsalgorithmlean}. However, ensuring that formal definitions faithfully represent the intended
mathematical and physical concepts remains a challenge~\citep{lu2026multiagentautoformalizationtensornetwork,zhang2026leanquantumalgframeworkaiagents}. This motivates the active involvement of domain experts in reviewing AI-generated formalizations. 

\begin{figure}[!htb]
\centering
\includegraphics[width=0.5\linewidth]{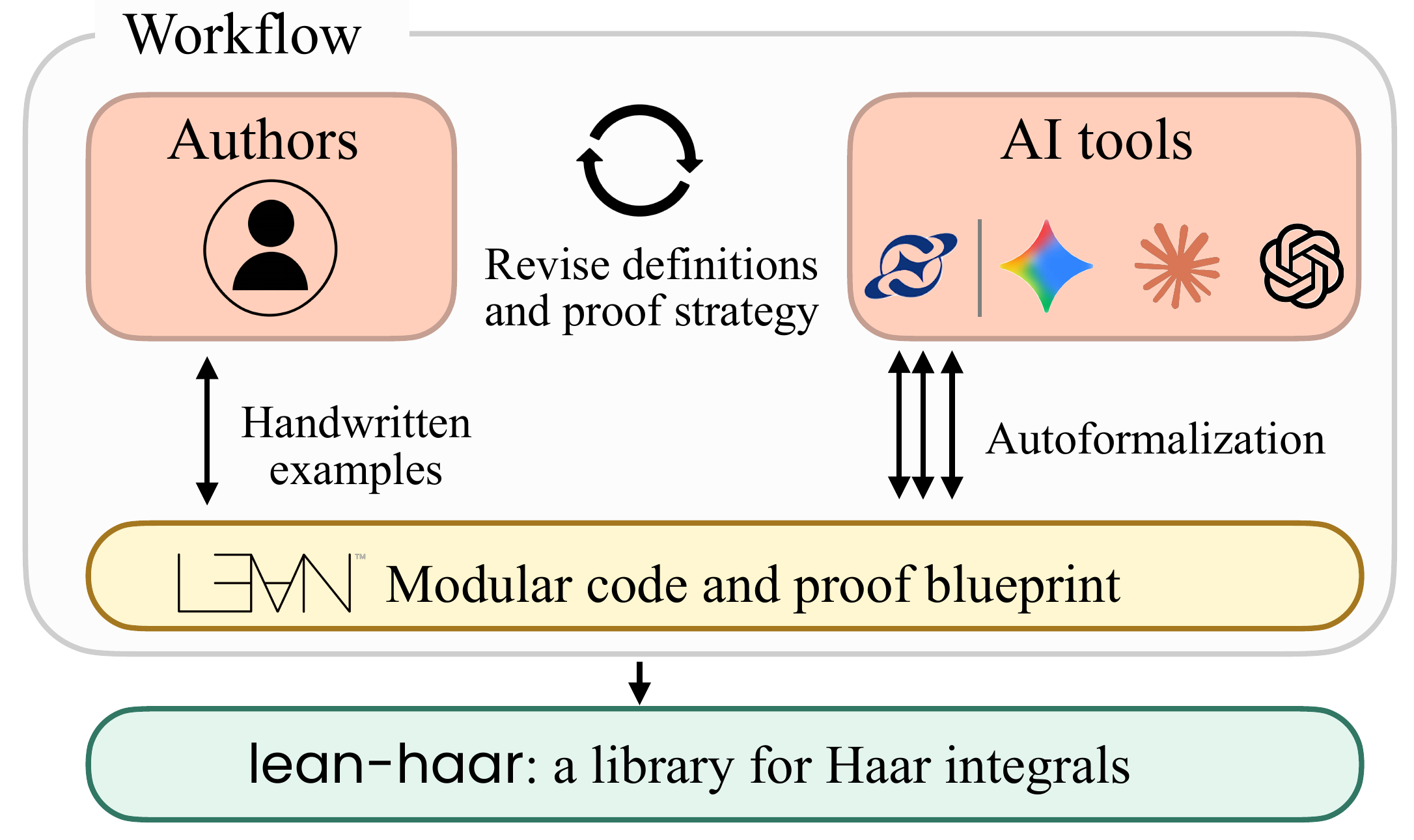}
\caption{
Workflow for developing the {\tt lean-haar} repository.
The human user determines the intended mathematical results and reviews AI-generated code, evaluating proposed definitions, proofs, and repository organization.
Through dozens of rounds of natural language dialogue and revision with the AI tools per section, the user and tools iteratively refine the formalization into a reusable library and applications. An initial blueprint following the QIT textbook~\cite{watrous2018theory} guided early development, but the final code significantly deviated from it, so we update the blueprint to match the current code.
}
\label{fig:workflow}
\end{figure}

In this work, we present \texttt{lean-haar}, a Lean~4 library for Haar integration and Weingarten calculus in quantum information theory. We autoformalize the commutant formulation of Schur-Weyl duality and the expansion of Haar moments in permutation operators. Recurring quantum information calculations require integrals over Haar random unitaries, making reusable tools for these calculations practical. 
This emphasis on reusable infrastructure aligns with the broader work on the role of AI in open-source quantum software~\citep{li2026perspectiveaiquantumopensource}.
Most of the Lean code was generated with the assistance of Codex, Claude, and Aristotle~\citep{achim2025aristotleimolevelautomatedtheorem}.
Our workflow, illustrated in \figref{fig:workflow}, involves iterative human review of definitions, proof strategies, and library organization. 

In the rest of the paper, we first review related formalization projects in quantum information theory that overlap directly with our library. In \secref{sec:proof}, we present the abstract mathematical Schur-Weyl duality statement followed by the matrix formulation of Weingarten calculus used in quantum information theory. Finally, in \secref{sec:examples}, we provide concrete examples of calculations following well-established tutorials~\cite{mele2024introduction}. Since we started the journey, AI tools have been rapidly changing. Nevertheless, we discuss our experiences with AI-assisted formalization, including challenges concerning proof dependencies and the physical interpretation of definitions, in \appref{app:lean}, and hope this discussion is useful.

\subsection{Relevant prior works}

Recent developments in Lean projects for quantum information have focused on overlapping infrastructure, such as error correction or finite-dimensional quantum mechanics. We summarize directly related works in Table~\ref{tab:lean_related_work}. One major result was the formalization of the generalized quantum Stein's lemma in quantum resource theory.
The original proof had a gap, and the Lean formalization follows the corrected proof that filled in the gap~\cite{hayashi2025generalized, meiburg2025formalizationgeneralizedquantumsteins}.
The repository, Lean-QuantumInfo, was later merged with Physlib (formerly HepLean) to form the physics Lean library, and provides reusable finite-dimensional matrix basis for quantum information ~\cite{meiburg2025formalizationgeneralizedquantumsteins, tooby2025heplean}. 
In {\tt lean-haar}, we build on the foundations of both Physlib and Mathlib, aiming to make the results and interfaces useful beyond the calculations in this project.
We use the commutant form of the Schur-Weyl duality to express tensor power Haar twirls as linear combinations of permutation operators.
At general tensor order, the Weingarten system of linear equations characterizes the coefficients for this expansion.
Our framework supports tools for explicit moment calculations and applications such as quantum machine learning, classical shadows, and random circuits. 

Among existing repositories, Lean-Quantum~\cite{kasaura2026leanquantumaiassistedformalizationquantum} and Lean-QIT~\cite{zhu2026leanqitformalinfrastructurequantum} have relevant overlap with our work in Haar integration.
Lean-Quantum defines a basis-independent operator framework for proving entropy inequalities, part of which involves introducing a normalized Haar measure and proving a first-moment twirling identity~\cite{kasaura2026leanquantumaiassistedformalizationquantum}. Such a first-order identity also follows directly from Schur's lemma. Our work focuses on the commutants to calculate higher tensor power moments, which arise when considering multiple copies of a quantum system. Lean-QIT's paper develops operational definitions and coding theorems for quantum information~\cite{zhu2026leanqitformalinfrastructurequantum}. Its recently updated public repository has a direct overlap with our higher-order Haar twirling formalization. It defines a matrix unitary twirl for arbitrary tensor order, proves formulas involving symmetric subspace projections, and evaluates the second-order twirl. Our emphasis here is on deriving the abstract Schur-Weyl duality, the Weingarten calculus, and their use in examples of moments and circuit calculations.

As the suite of Lean libraries continues to broaden in scope, there exist several libraries that are not necessarily dedicated to quantum information, but do have nontrivial overlap in related definitions. A recent AI-written library, Tau Ceti~\cite{tauceti2026repository}, has a human-written roadmap outlining the mathematical scope and suggested definitions achieved at each stage of development, ultimately intended to fill in gaps in mathematical theory downstream of Mathlib. While roadmap writing is itself a mix of human guidance and review with AI support, the entirety of the code in the Tau Ceti library itself is AI-written. Tau Ceti~\cite{tauceti2026repository} provides the full irreducible representation decomposition of the tensor power space. A separate autoformalization of Schur-Weyl
duality follows Etingof’s graduate textbook~\cite{etingof2011introduction}.
In \lstinline{lean-haar}, formalization focuses on the commutant formulation, which we connect to the unitary group as needed for Haar averaging calculations.

In other subfields of quantum physics, TNLean concentrates on tensor-network states and operators~\cite{lu2026multiagentautoformalizationtensornetwork}. While both our work and TNLean use tensor structures, our work averages fixed tensor powers using the Schur-Weyl duality to expand the result in terms of permutation operators, which differs from TNLean's focus on contracting local tensors. A related tensor formalism also appears in HepLean, which introduces tensor-index notation such as used by Wick's theorem for high-energy physics~\cite{tooby2025heplean, toobysmith2024formalizationphysicsindexnotation}.

Other repositories present frameworks that are adjacent to the developments in quantum formalization. QECLean formalizes a framework for stabilizer quantum error-correcting codes and verifying their properties~\cite{jain2026specifying}. Lean-QuantumAlg formalizes claims on quantum algorithm execution, correctness, and resources, with an extensive case study of Shor's algorithm~\cite{zhang2026leanquantumalgframeworkaiagents,zhang2026buildingshorsalgorithmlean}. To evaluate AI provers on tasks from such libraries, ~\refcite{zhang2026benchmarkingagentsprovingtheorems,yin2026axqmtextbookscalebenchmarkformal} proposed quantum proof benchmarks for AI provers (Lean-QuantumAlg-Bench, Lean-QIT-Bench and AxQM), which reject proofs that contain \lstinline{sorry} or add axioms. 

More recently, many theoretical results have been formalized with the assistance of AI tools. The Lean formalization accompanying ~\refcite{mele2026verifiablequantumadvantagerandom} proves a tensor power commutant theorem for tensor order $k$ at most dimension $d$, and an inverse-Gram Weingarten formula under the stronger bound $d\ge 2k!$. It uses these results to bound the global Haar mean of the OTOC, which enters a variance lower bound for random circuits. This work has substantial mathematical overlap with ours. {\tt lean-haar} complements it by organizing arbitrary order moments, together with coefficient calculations and physics applications, as a reusable layer intended to build on Mathlib and Physlib.
As another example, TNLean contains a formalization of an AI-generated proof of $2d$ area laws of unique ground states of local, gapped Hamiltonians on the square lattice~\cite{openai2darea, lu2026multiagentautoformalizationtensornetwork}. 
Taking steps closer to physics, \refcite{douglas2026formalizationqft} formalizes infinite-dimensional systems in quantum field theories.  Overall, these developments point towards workflows in which humans or AI propose new theories with Lean proof checking them~\cite{krippendorf2026physicscodescanstheorems, barkeshli2026artificialintelligencestructuremathematics, douglas2026axiomsphysicalreasoningcodifying}. 

\begin{table}[t]
\centering
\small
\setlength{\tabcolsep}{5pt}
\renewcommand{\arraystretch}{1.16}
\setlength{\belowcaptionskip}{6pt}
\caption{Related Lean formalization projects and their comparison to \lstinline{lean-haar}.}
\label{tab:lean_related_work}
\begin{tabular}{@{}ll@{}}
\hline\hline
\parbox[t]{0.20\textwidth}{\raggedright\strut \textbf{}\strut} &
\parbox[t]{0.75\textwidth}{\raggedright\strut \textbf{Related Formalization Projects to {\tt lean-haar}}\strut}\\[4pt]

\hline
\parbox[t]{0.20\textwidth}{\raggedright\strut Physlib-QuantumInfo (Lean-QuantumInfo)~\cite{meiburg2025formalizationgeneralizedquantumsteins}\strut} &
\parbox[t]{0.75\textwidth}{\raggedright\strut Formalizes the generalized quantum Stein's lemma and develops finite dimensional quantum mechanics for entropy and hypothesis-testing results.\strut}\\[4pt]

\parbox[t]{0.20\textwidth}{\raggedright\strut Lean-Quantum~\cite{kasaura2026leanquantumaiassistedformalizationquantum}\strut} &
\parbox[t]{0.75\textwidth}{\raggedright\strut Develops basis independent quantum operator theory, entropy inequalities and normalized Haar integration. It directly overlaps with {\tt lean-haar} in Haar averaging, including a one-copy twirl expressed through the normalized partial trace.\strut}\\[4pt]

\parbox[t]{0.20\textwidth}{\raggedright\strut Lean-QIT~\cite{zhu2026leanqitformalinfrastructurequantum}\strut} &
\parbox[t]{0.75\textwidth}{\raggedright\strut Provides operational definitions of finite-dimensional quantum information theory, as well as applications such as channel capacities and coding theorems. Its current repository also defines Haar twirls at arbitrary order and evaluates the second-order twirl. \strut}\\[4pt]

\parbox[t]{0.20\textwidth}{\raggedright\strut TNLean~\cite{lu2026multiagentautoformalizationtensornetwork}\strut} &
\parbox[t]{0.75\textwidth}{\raggedright\strut Formalizes tensor network theory, including the fundamental theorem and canonical forms for matrix-product states. 
\strut}\\[4pt]

\parbox[t]{0.20\textwidth}{\raggedright\strut QECLean~\cite{jain2026specifying}\strut} &
\parbox[t]{0.75\textwidth}{\raggedright\strut Specifies and verifies quantum error correcting codes, with reusable stabilizer code.
\strut}\\[4pt]

\parbox[t]{0.20\textwidth}{\raggedright\strut Lean-QuantumAlg / Shor~\cite{zhang2026leanquantumalgframeworkaiagents,zhang2026buildingshorsalgorithmlean}\strut} &
\parbox[t]{0.75\textwidth}{\raggedright\strut Formalizes quantum algorithm for correctness and resource claims, such as Shor's algorithm. 
\strut}\\[4pt]

\parbox[t]{0.20\textwidth}{\raggedright\strut HepLean (now Physlib)~\cite{tooby2025heplean,toobysmith2024formalizationphysicsindexnotation}\strut} &
\parbox[t]{0.75\textwidth}{\raggedright\strut Provides shared physics formalization for high energy physics and tensor-index notation.
\strut}\\[4pt]

\parbox[t]{0.20\textwidth}{\raggedright\strut Tau Ceti~\cite{tauceti2026repository}\strut} &
\parbox[t]{0.75\textwidth}{\raggedright\strut Develops Schur-Weyl representation theory, including a partition-indexed decomposition and the related centralizer theorem.
This includes an irreducible decomposition beyond the
commutant formulation used in \lstinline{lean-haar}, which uses the commutant formulation to characterize Haar moments and Weingarten coefficients.
\strut}\\[4pt]

\parbox[t]{0.20\textwidth}{\raggedright\strut OTOC formalization by Mele et al.~\cite{mele2026verifiablequantumadvantagerandom}\strut} &
\parbox[t]{0.75\textwidth}{\raggedright\strut Formalizes the tensor power commutant for $k\le d$ and an inverse-Gram Weingarten formula for $d\ge 2k!$, applying them to OTOC fluctuation bounds for random circuits.
\strut}\\[4pt]

\parbox[t]{0.20\textwidth}{\raggedright\strut
\textbf{{\tt lean-haar} (this work)}\strut} &
\parbox[t]{0.75\textwidth}{\raggedright\strut Connects unitary Haar integration to Schur-Weyl commutants and Weingarten calculus, with explicit low-order moments and circuit averages. Interfaces support example applications, such as QML trace identities, classical shadow and higher random circuit moment calculation.\strut}\\[4pt]
\hline\hline
\end{tabular}
\end{table}

\section{Proof overview}\label{sec:proof}
The formalized library relies on Schur-Weyl duality in representation theory, which was the main technical block at the start of the project.  Here we present a commutant version of the theorem adapted to the context of applying it to random unitary calculations in quantum information~\cite{mele2024introduction}. We organize the library into two layers: 1) general mathematical results and interfaces, including tensor power actions, the abstract Schur-Weyl theorem, and the matrix Haar moment interfaces for applications; 2) specific calculations for random circuits, including explicit Weingarten coefficients and circuit contractions, which are specific to applications.

\subsection{Schur-Weyl duality}
The Schur-Weyl duality relates the irreducible representations of finite-dimensional general linear groups and the symmetric groups. 
Given $\sigma \in S_k$, the permutation operator $V_d(\sigma)$ is the unitary matrix that satisfies
\begin{equation}\label{eq:perm_action}
    V_d(\sigma) |\psi_1 \rangle \otimes \dots |\psi_k \rangle = |\psi_{\sigma^{-1}(1)}\rangle \otimes \dots \otimes |\psi_{\sigma^{-1}(k)}\rangle
\end{equation}
for all $|\psi_1 \rangle, \dots, |\psi_k\rangle \in \mathbb{C}^{d}$. Mathlib represents $(\cc^d)^{\otimes k}$ as \lstinline{TensorPower ℂ k (Fin d → ℂ)}: the tensor product indexed by finite type \lstinline{Fin k}, whose elements are $0,\dots,k-1$. First, we define the representation of the symmetric group $S_k$ as the permutation operators in the space $(\cc^d)^{\otimes k}$. 
\newpage
\begin{lstlisting}
def permOp (d : ℕ) {k : ℕ} :
    Representation ℂ (Equiv.Perm (Fin k)) (TensorPower ℂ k (Fin d → ℂ)) where
  toFun σ := (PiTensorProduct.reindex ℂ (fun _ : Fin k => Fin d → ℂ) σ).toLinearMap
  map_one' := by ...
  map_mul' σ τ := by ...
\end{lstlisting}

Mathlib's \lstinline{PiTensorProduct.reindex} permutes the tensor factors, where the fields \lstinline{map_one'} and \lstinline{map_mul'} prove that identity and multiplication are preserved. \lstinline{permOp d σ} is the operator $V_d(\sigma)$. For clarity, we have omitted the proof steps here and in the rest of the paper. 
Secondly, consider the diagonal action of $g\in \END(\cc^d)$ on the tensor space $(\cc^d)^{\otimes k}$:
\begin{equation}
    g^{\otimes k} \left(|\psi_1 \rangle \otimes \dots |\psi_k  \rangle \right)= g|\psi_1 \rangle \otimes \dots \otimes g|\psi_k \rangle, \quad \forall g \in \END(\cc^d).
\end{equation}

\begin{lstlisting}
noncomputable def diagAction (d k : ℕ) :
    Module.End ℂ (Fin d → ℂ) →* Module.End ℂ (TensorPower ℂ k (Fin d → ℂ)) :=
  PiTensorProduct.mapMonoidHom.comp (Pi.constMonoidHom (Fin k) _)
\end{lstlisting}

The map $..\rightarrow * ..$ indicates that identity and multiplication are preserved. The homomorphism type check is inherited from the bundling of two maps: 1) 
\lstinline{Pi.constMonoidHom (Fin k) _ } sends $g$ to a constant tuple $(g, \cdots, g)$. The proof of identity and multiplication is preserved element-wise; and 2) \lstinline|PiTensorProduct.mapMonoidHom| sends the tuple $(g, \cdots, g)$ to a tensor product $g \otimes \cdots \otimes g$. 

With these definitions, we state the commutant version of the Schur-Weyl duality. 
\begin{theorem}[Schur-Weyl Duality (Commutant version)~\cite{mele2024introduction}]\label{thm:schur_weyl}
Let $\mathcal{D}_{d,k}=\{g^{\otimes k}, \, g \in \END(\cc^d)\}$ be the diagonal image of linear operators. Then, its commutant is the same as the permutation span:
\begin{equation}
    \mathrm{Comm}(\mathcal{D}_{d,k}) = \mathrm{Span}\{V_{\pi} : \pi \in S_{k} \}.
    \label{eq:schurweyl}
\end{equation}
\end{theorem}
\begin{lstlisting}
theorem schur_weyl :
    (Subalgebra.centralizer ℂ (Set.range (diagAction d k))).toSubmodule =
      Submodule.span ℂ (Set.range (permOp (k := k) d)) :=
  le_antisymm centralizer_diagImage_subset_span_permImage
    span_permImage_subset_centralizer_diagImage
\end{lstlisting}

Here \lstinline{Set.range (diagAction d k)} and \lstinline{Set.range (permOp (k := k) d)} are the sets $\mathcal{D}_{d,k}$ and $\{V_\pi : \pi \in S_k\}$ of operators on $(\cc^d)^{\otimes k}$. The formalized equality equates two objects of type \lstinline{Submodule} by converting the left-hand side. 
\lstinline{Subalgebra.centralizer ℂ S} is the commutant of a set \lstinline{S}, which is an algebra, and \lstinline{.toSubmodule} views it as a linear subspace. \lstinline{Submodule.span ℂ X} is the subspace of all linear combinations of elements of
\lstinline{X}. For the permutation representation \lstinline{permOp}, the span of its range is the image of the group algebra $\cc[S_k]$. Here \lstinline{permImage} forms the image of the representation of the permutation group so that its span is the image of the group algebra $\cc[S_k]$. The proof states the inclusions in both directions. Therefore, the two subspaces of $\mathrm{End}((\cc^d)^{\otimes k})$ must be equal.

Haar invariance implies that the moment operator commutes with every unitary tensor power. To apply \thmref{thm:schur_weyl}, note that the commutant of unitary tensor powers coincides with that of arbitrary linear operator tensor powers~\cite{watrous2018theory}:
\begin{equation}
    \mathrm{Comm}\bigl(\{U^{\otimes k}: U\in\mathrm{U}(d)\}\bigr)
=\mathrm{Comm}(\mathcal{D}_{d,k}).
\end{equation}
This is proven by extending commutation with diagonal unitary tensor powers to arbitrary diagonal tensor powers, and applying singular value decomposition to a general matrix. By Schur–Weyl duality, the moment operator therefore lies in the permutation span. In the following section, we discuss how Weingarten calculus determines the coefficients of this expansion, which are unique when \(k\leq d\).

\subsection{Weingarten coefficients}\label{sec:body_weingarten_coefficients}

Let $O \in \mathrm{End((\cc^d)^{\otimes k})}$ and let $\mu_H$ be the normalized Haar measure on the unitary group $U(d)$. We first define the moment operator as the Haar average of $O$, then determine its coefficients in the permutation span. The Haar moment on $O$ is 
\begin{equation}\label{eq:momentOp_def}
    \mathcal{M}(O) := \mathbb{E}_{U\sim \mu_{H}}[U^{\dagger \otimes k} O U^{\otimes k}] = \int_{U \sim \mu_{H}} U^{\dagger \otimes k} O U^{\otimes k}d \mu_{H}(U),
\end{equation}
where the integration measure is defined by specializing Mathlib's Haar measure to $U(d)$:
\begin{lstlisting}
abbrev haarProb (d : ℕ) : Measure (Matrix.unitaryGroup (Fin d) ℂ) :=
  Measure.haarMeasure (⊤ : TopologicalSpace.PositiveCompacts (Matrix.unitaryGroup (Fin d) ℂ))    
\end{lstlisting}
The argument $\top$ denotes the whole compact group $U(d)$. Mathlib normalizes the Haar measure~\citep{mathlib2020, vandoorn2021formalizedhaarmeasure}, yielding the probability measure \lstinline{haarProb d}.
To construct the average, we represent $\mathcal{M}(O)$ as a matrix in the computational basis of dimension $d^k$. Its definition takes a probability measure $\mu$ and the unitary group: 
\begin{lstlisting}
def momentOp (k : ℕ) (μ : Measure (Matrix.unitaryGroup (Fin d) ℂ))
    [IsProbabilityMeasure μ] : MatrixMap (Fin k → Fin d) (Fin k → Fin d) ℂ where
  toFun O := ∫ U,
    let V := Matrix.piProd (fun _ : Fin k => U.val)
    Vᴴ * O * V ∂μ
  map_add' O Y := by ...
  map_smul' c O := by ...
\end{lstlisting}
Here \lstinline{momentOp k (haarProb d)} denotes the map in \equref{eq:momentOp_def}, and has the type of a linear map as \lstinline{MatrixMap} in Physlib (QuantumInfo). We later prove its complete positivity as well as identity and trace preserving properties.

Schur-Weyl duality says that the moment operator $\mathcal{M}(O)$ is spanned by permutation operators $V_d(\pi)$ with coefficients $c_\pi$ such that 
\begin{equation}
    \mathcal{M}(O) = \sum_{\pi \in S_{k}} c_{\pi} V_{d} (\pi).
    \label{eq:moment_op}
\end{equation}

Taking the Hilbert–Schmidt inner product of both sides of \equref{eq:moment_op} with \(V_d(\sigma)\), we obtain a system of linear equations satisfied by the coefficients \(c_\pi\):
\begin{equation}\label{eq:gram_def}
  G(\sigma,\pi) := \tr \left(V_d(\sigma)^\dagger V_d(\pi)\right),
\end{equation}
where the trace evaluates to $\tr\left(V_d(\sigma)^\dagger V_d(\pi)\right) = d^{\#(\sigma^{-1}\pi)}$ and $\#(\sigma)$ counts the cycles of $\sigma$.
Since the permutation operators commute with $U^{\otimes k}$, Haar averaging preserves these overlaps $\Tr\left( V_d(\sigma)^\dagger \mathcal{M}(O)\right) = \Tr\left( V_d(\sigma)^\dagger O\right)$.
The coefficients $c_\pi$ are determined by taking these overlaps with $V(\sigma)$ in \equref{eq:moment_op} and give a set of linear equations:
\begin{equation}\label{eq:weingarten_system}
  b_\sigma(O) := \tr\!\left(V_d(\sigma)^\dagger O\right)
  = \sum_{\pi\in S_k}G(\sigma,\pi)c_\pi,
  \qquad \vec{b}(O) = G\, \vec{c},
\end{equation}
where the vector notation denotes the coefficients labeled by the permutations $\vec{c}=\{c_\sigma, \sigma \in S_k\}$.

The theorem \lstinline{weingarten_moment_haar} asserts that the same coefficients satisfy both the moment expansion and the trace equations. The following Lean-style pseudocode states the system of equations from \equref{eq:gram_def} and \equref{eq:weingarten_system} and uses a shorthand \lstinline{P[d] $\pi$} for the matrix $V_d(\pi)$:
\begin{lstlisting}
theorem weingarten_moment_haar (k : ℕ)
    (O : Matrix (Fin k → Fin d) (Fin k → Fin d) ℂ) :
  -- There exist coefficients, one for each permutation.
  ∃ c : Equiv.Perm (Fin k) → ℂ,
    -- (1) hmoment: the Haar average is this permutation sum.
    (momentOp k (haarProb d) O = ∑ π, c π • P[d] π) ∧
    -- (2) hperm: the same coefficients satisfy every trace equation.
    (∀ σ, b σ = ∑ π, G σ π * c π ):= by ...
\end{lstlisting}
For the examples in \secref{sec:moments}, unpacking this theorem introduces the coefficient function $c$ and names the two proof hypotheses \lstinline{hmoment} and \lstinline{hperm}. We solve the equations in \lstinline{hperm} and substitute the resulting coefficients into \lstinline{hmoment}. The theorem holds for arbitrary $d$ and $k$. 
When \(k\leq d\), the permutation operators are linearly independent, and the Gram matrix is invertible. In this case, the coefficients are uniquely determined by
$\vec{c}\,(O)=G^{-1}\vec{b}\,(O)$, 
where the entries of the inverse Gram matrix are the Weingarten coefficients,
$
(G^{-1})_{\sigma,\pi}
=\mathrm{Wg}(\sigma^{-1}\pi,d).
$
We formalize this inverse-Gram expression in \lstinline{momentOp_haar_eq_sum}.
For $k=1,2$ we solve the trace equations directly in Lean. For $k=4$ we use the external symbolic software HaarPy~\cite{Cardin2026} to obtain exact candidate Weingarten formulas. For such external calculations, HaarPy obtains analytical expressions for the fourth-order Weingarten coefficients, and then we verify the corresponding inverse-Gram identity in Lean. This allowed us to benefit from existing computational tools while keeping the correctness of the final theorem independent of their implementation.

\begin{figure}[!htb]
\centering
\includegraphics[width=0.9\linewidth]{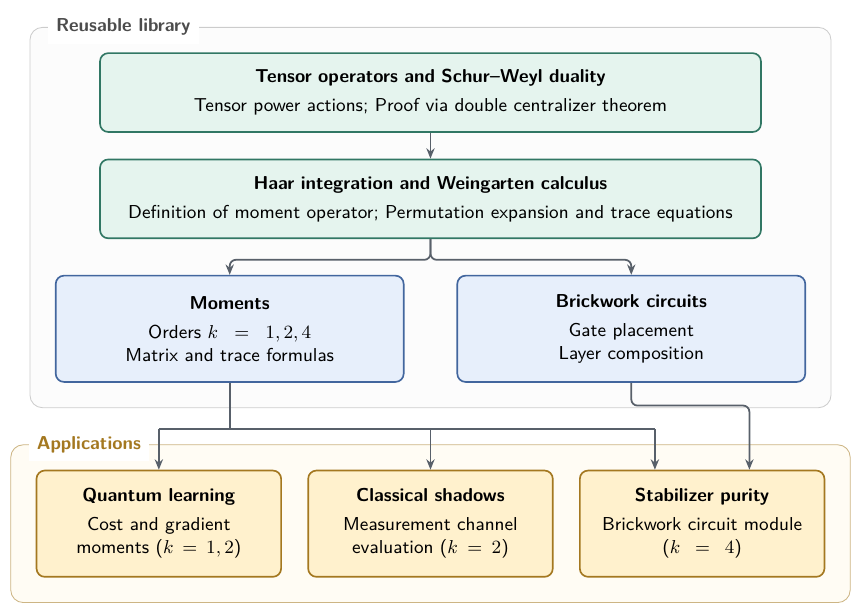}
\caption{Overall structure of {\tt lean-haar}. Core layers connect tensor operators and Schur-Weyl duality to Haar integration and Weingarten calculus. Explicit moments and circuit composition provide reusable interfaces for the examples below ($k$ denotes moment order). 
}
\label{fig:dependencies}
\end{figure}


\section{Examples}\label{sec:examples}

Here, we provide examples of simple theorems that are formalized using the presented framework. 
These theorems are simple and serve the purpose of demonstrating how the \lstinline{lean-haar} framework can be applied in different contexts. We follow the notations in \refcite{mele2024introduction} and refer readers interested in the details of these examples therein.

\subsection{Haar Moments}\label{sec:moments}
We first walk through a minimal example of a $k=1$ moment operator.

\begin{theorem}[First moment expectation.]\label{thm:first_moment_exp}
    Let $\mu_{H}$ denote the normalized Haar measure on $U(d)$ with $d \ge 1$.
    Given $O \in \mathcal{L}(\mathbb{C}^{d})$, we have
    \begin{equation}\label{eq:k1moment}
        \mathbb{E}_{U \sim \mu_{H}} [U^{\dagger}OU] = \frac{\text{Tr}(O)}{d} I.
    \end{equation}
\end{theorem}

The high-level proof applies the Schur-Weyl duality.
By Theorem~\ref{thm:schur_weyl}, the first-order moment operator is proportional to the identity operator, since every permutation of one element is a map to itself,
\begin{equation}
    \mathbb{E}_{U \sim \mu_{H}} [U^{\dagger} O U] = c_{I} I,
\end{equation}
where $c_{I} \in \mathbb{C}$ is some coefficient.
Taking the trace of both the left- and right-hand sides and rearranging yields
\begin{equation}
    \begin{split}
        \text{Tr}(O) =  c_{I} d \Rightarrow c_{I} = \frac{\text{Tr}(O)}{d}.
    \end{split}
\end{equation}
The Lean code roughly follows this logical order.
At a high level, the theorem takes a matrix $O$.
The proof calls on several short lemmas that were proven previously and which we highlight the purpose of below. 

\begin{lstlisting}
theorem k1_moment [NeZero d] (O : Matrix (Fin 1 → Fin d) (Fin 1 → Fin d) ℂ) :
    momentOp 1 (haarProb d) O = (O.trace / (d : ℂ)) • 1 := by
  obtain ⟨c, hmoment, hperm⟩ := weingarten_moment_haar 1 O
  specialize hperm 1
  -- hmoment : momentOp 1 (haarProb d) O = c 1 • 1
  -- hperm   : O.trace = c 1 * (d : ℂ)
  -- `NeZero d` gives `d ≠ 0`, so `c 1 * d / d = c 1`.
  rw [hmoment, hperm, mul_div_cancel_right₀ (c 1) (NeZero.natCast_ne d ℂ)]
\end{lstlisting}
The first line of the code \lstinline{obtain} $\langle$ \lstinline{c, hmoment, hperm} $\rangle$ \lstinline{:= weingarten_moment_haar 1 O} obtains hypotheses that are a consequence of the Schur-Weyl duality.
Specifically, \lstinline{c} is a function mapping $S_{1} \rightarrow \mathbb{C}$ denoting the coefficients for permutations, \lstinline{hmoment} is the moment expansion defined in \equref{eq:moment_op}.
\lstinline{hperm} denotes the linear system of equations in \equref{eq:weingarten_system}.
\lstinline{specialize hperm 1} selects the trace equation for the identity $\sigma = 1$.
A final series of substitutions and cancellations is made using the rewrite \lstinline{rw} tactic.
The hypothesis \lstinline{hmoment} replaces \lstinline{momentOp 1 (haarProb d) O} with $c_1 I$, transforming the goal into
\begin{equation}
    c_{1} I = \frac{\text{Tr}(O)}{d} I.
\end{equation}
Similarly, \lstinline{hperm} replaces $\text{Tr}(O)$ in the numerator on the right-hand side with $c_1 d$, yielding the expression
\begin{equation}
    c_{1} I = \frac{c_{1} d}{d} I,
\end{equation}
where \lstinline{mul_div_cancel_right₀} cancels the factor of $d$ in the numerator and denominator of the fraction, using $d \neq 0$ (\lstinline{NeZero.natCast_ne d} $\mathbb{C}$).
This leaves the identity $c_{1} I = c_{1} I$, concluding the proof.

For $k=2$, the permutation span contains the identity $\mathbb{I}$ and the swap $\mathbb{F}$, defined by $\mathbb{F}(v\otimes w)=w\otimes v$. The same proof approach now gives two coefficients.

\begin{theorem}[Second moment expectation.]\label{thm:second_moment_exp}
    Let $\mu_H$ be the normalized Haar measure on $U(d)$, with $d\ge2$.
    Given $O \in \mathcal{L}((\mathbb{C}^{d})^{\otimes 2})$, we have
    \begin{equation}
        \mathbb{E}_{U \sim \mu_{H}} [U^{\dagger \otimes 2} O U^{\otimes 2}] = c_{\mathbb{I}, O} \mathbb{I} + c_{\mathbb{F}, O} \mathbb{F},
    \end{equation}
    where
    \begin{equation}
        c_{\mathbb{I}, O} = \frac{\text{Tr}(O) - d^{-1} \text{Tr}(\mathbb{F}O)}{d^2 - 1} \text{ and } c_{\mathbb{F}, O} = \frac{\text{Tr}(\mathbb{F}O) - d^{-1} \text{Tr}(O)}{d^2 - 1}.
    \end{equation}
\end{theorem}

The bulk of the Lean proof simplifies and solves the $2 \times 2 $ system of equations following \equref{eq:weingarten_system}. The excerpt below shows how we extract and substitute the coefficients, with the finite-sum reductions and coefficient proofs omitted.
\begin{lstlisting}
-- Excerpt from k2_moment (d : ℕ) [Fact (2 ≤ d)].
obtain ⟨c, hmoment, hperm⟩ := weingarten_moment_haar 2 O

-- Use hperm to solve for both coefficients.
-- ... proofs of h_id and h_swap omitted ...
  have h_id:= hperm (Equiv.refl (Fin 2)) /-Tr(O) = c(e) d^2 + c(swap) d-/
  have h_swap := hperm (Equiv.swap (0 : Fin 2) 1)  /-Tr(FO) = c(e) d + c(swap) d^2-/

-- define the identity and swap coefficients ...
  let c_id := c (Equiv.refl (Fin 2))
  let c_swap := c (Equiv.swap (0 : Fin 2) 1)
  
-- ... solve for c_id and c_swap, obtaining hc_id and hc_swap ...
  have hc_id : c_id = (O.trace - (d : ℂ)⁻¹ * ($\mathbb{F}$ d * O).trace) / ((d : ℂ)^2 - 1) := by...
  have hc_swap : c_swap = (($\mathbb{F}$ d * O).trace - (d : ℂ)⁻¹ * O.trace) /
      ((d : ℂ)^2 - 1) := by  ...
rw [hmoment, hc_id, hc_swap]
\end{lstlisting}

\subsection{Applications: formalizable calculations}
This subsection collects three application examples that we formalize in Lean. 
Below, we present basic theorems for the respective applications that demonstrate the framework in different contexts.
Complete code for these applications is presented in the GitHub repository.

\subsubsection{Quantum Machine Learning}
The objective of quantum machine learning (QML) is to obtain some set of parameters that optimize a given cost function.
Let $\rho_0$ be a state and $O$ be a Hermitian observable, and $U(\theta)$ be the parametrized unitary defining the cost function as 
\begin{equation}
    C(\theta) = \text{Tr}[U(\theta) \rho_{0} U^{\dagger} (\theta) O].
    \label{eq:qml_cost_function}
\end{equation}
We write $C(U)=\operatorname{Tr}(U\rho_0U^\dagger O)$ when averaging over unitaries.
In the code, this is formalized over the unitary group as
\begin{lstlisting}
def cost (ρ O : Matrix (Fin d) (Fin d) ℂ) (U : Matrix.unitaryGroup (Fin d) ℂ) : ℂ :=
  (star (U : Matrix (Fin d) (Fin d) ℂ) * O * U.val * ρ).trace
\end{lstlisting}

In QML, it is common to compute the variance of the cost function
$\operatorname{Var}(C)=\mathbb E[C(U)^2]-\mathbb E[C(U)]^2$.
The first-moment example computes the mean, and the additional part computes the second moment $\mathbb E[C(U)^2]$.
Using $(\operatorname{Tr}A)^2=\operatorname{Tr}(A\otimes A)$, we rewrite the squared cost as a trace on two copies of the system. Averaging then gives
\begin{equation}
    \mathbb E_{U\sim\mu_H}[C(U)^2]
    =\operatorname{Tr}\!\left[\rho_0^{\otimes2}\mathcal M(O^{\otimes2})\right],
\end{equation}
where $\mathcal M$ is the Haar moment operator with $k=2$.
Theorem~\ref{thm:second_moment_exp} expresses $\mathcal M(O^{\otimes2})$ as a linear combination of the identity and swap, so evaluating the cost's second moment reduces to taking their traces against $\rho_0^{\otimes2}$.

The Lean theorem \texttt{haar\_expectation\_cost\_sq} writes $C(U)^2=\operatorname{Tr}[\rho_0^{\otimes2}(U^\dagger OU)^{\otimes2}]$, and applies the second-moment result to $O^{\otimes2}$. 
An exact unitary $2$-design has the same first and second moments as the Haar distribution $\mu_H$, so these formulas also hold for exact 2-designs and the Lean statements integrate against \lstinline{haarProb d}.
Further details on conventions and proofs are described in Section 9.3 of~\refcite{mele2024introduction}.

\subsubsection{Classical Shadows}
In classical shadows, we seek to estimate $\operatorname{Tr}(O_i\rho)$ from measurements, where $\rho$ is an unknown state and $\{O_i\}$ is a set of observables~\cite{huang2020predicting}. Consider sampling a Haar-random unitary $U$ and measuring $U\rho U^\dagger$ in the computational basis. The record $(U,b)$ determines the snapshot $S_{U,b}=U^\dagger|b\rangle\langle b|U$.

Physlib provides the state type \lstinline{MState}, the measurement type \lstinline{POVM}, and the outcome probabilities \lstinline{POVM.measure}.
A \lstinline{POVM X $\iota$} uses $X$ to label outcomes and $\iota$ to label basis vectors, with proof fields \lstinline{nonneg} and \lstinline{normalized} proving positivity and that the effects sum to the identity.
Our extension \lstinline{POVM.unitaryBasis}, in the module \lstinline{LeanHaar.ForPhyslib.POVM}, constructs this object for a rotated computational basis:
\begin{lstlisting}
def unitaryBasis {ι : Type*} [Fintype ι] [DecidableEq ι]
    (U : Matrix.unitaryGroup ι ℂ) : POVM ι ι where
  mats b := (MState.pure (Ket.basis b)).M.conj (star U : Matrix ι ι ℂ)
  nonneg b := by ...
  normalized := by ...
\end{lstlisting}
Physlib's \lstinline{MState.pure (Ket.basis b)} gives the pure basis state $|b\rangle\langle b|$ so conjugating by $U^\dagger \cdot U$ gives $U^\dagger|b\rangle\langle b|U$.
The proof of \lstinline{nonneg} uses preservation of positivity under conjugation, while \lstinline{normalized} uses unitarity to show $\sum_b S_{U,b}=I$. 

LeanHaar's \lstinline{measurementChannel} uses a finite family of snapshot operators \lstinline{S}, indexed by \lstinline{ι}, on a vector space \lstinline{V} over a field $\Bbbk$, with coefficients \lstinline{w}:

\begin{lstlisting}
variable (w : ι → $\Bbbk$) (S : ι → Module.End $\Bbbk$ V)
def measurementChannel : Module.End $\Bbbk$ V →ₗ[$\Bbbk$] Module.End $\Bbbk$ V :=
  ∑ x, w x • ((LinearMap.trace $\Bbbk$ V).comp
    (LinearMap.mulRight $\Bbbk$ (S x))).smulRight (S x)
\end{lstlisting}

Each summand composes $\rho\mapsto\rho S_x$, the trace, and $a\mapsto aS_x$, then multiplies by $w_x$. Their sum is therefore already a linear map in $\rho$. For classical shadows, we take $\Bbbk=\mathbb C$ and $V=\mathbb C^d$.
For a fixed $U$, Physlib's \lstinline{POVM.measure} gives the Born probability $\operatorname{Tr}(\rho S_{U,b})$ of outcome $b$, and \lstinline{measurementChannel} expresses the mean snapshot as a linear map in $\rho$:
\begin{equation}
 \mathcal C_U(\rho)=\sum_b\operatorname{Tr}(\rho S_{U,b})S_{U,b}.    
\end{equation}

Averaging the probability-weighted snapshots over \lstinline{haarProb d} gives the Haar measurement channel, and this average is constructed using the second Haar moment from \secref{sec:moments}. Additional notes and proofs of theorems proven in the {\tt lean-haar} repository are based on examples in Section 9.4 of~\refcite{mele2024introduction}.

\subsubsection{Fourth moments and stabilizer purity}

For an $n$-qubit pure state $\rho$, the second stabilizer R\'enyi entropy is $M_2(\rho)=-\log S(\rho)$, and the stabilizer purity is~\cite{turkeshi2025magic}
\begin{equation}
S(\rho)=\frac{1}{2^n}\sum_{P\in\mathcal P_n}[\tr(P\rho)]^4,
\qquad \mathcal P_n=\{I,X,Y,Z\}^{\otimes n}.
\end{equation}
To compute the expected stabilizer purity after a random circuit, let $U\sim\mu$ act on an $n$-qubit pure state $\rho_0$ and write $\rho_U=U\rho_0U^\dagger$.
Since $[\tr(P\rho_U)]^4=\tr(P^{\otimes4}\rho_U^{\otimes4})$, the averaged stabilizer purity is
\begin{equation}\label{eq:S_via_M}
S(\mu)=\mathbb E_{U\sim\mu}[S(\rho_U)]
 =\tr\!\left[\rho_0^{\otimes4}\,\mathcal M_\mu^{(4)}(Q_n)\right],
 \qquad Q_n=\frac1{2^n}\sum_{P\in\mathcal P_n}P^{\otimes4},
\end{equation}
where $\mathcal M_\mu^{(4)}(O)=\mathbb E_{U\sim\mu}[(U^\dagger)^{\otimes4}OU^{\otimes4}]$ applies the fourth moment channel to operator $O$. For the example below, we specialize to $n=4$ and $\rho_0=|0000\rangle\langle0000|$, and compute the expected stabilizer purity.
We construct a \lstinline{circuit} interface to define a brickwork circuit by a schedule of gate placements (\figref{fig:dependencies}).

On a ring of four qubits, layer $A$ acts on the pairs $(1,2)$ and $(3,4)$, and layer $B$ then acts on $(2,3)$ and $(4,1)$. The placement is denoted by the ordered pair of indices \lstinline{block : Fin 2 ↪ Fin 4}.
For each pair, \texttt{localGate} embeds a two-qubit gate in the register by acting as the identity on the other two qubits. The local definition \lstinline{$\Phi$ block} denotes the fourth moment operator for this single embedded gate
\lstinline{localGate}:
\begin{lstlisting}
  let Φ := fun block : Fin 2 ↪ Fin 4 =>
    momentOp 4 ((haarProb (2 ^ 2)).map (localGate 2 block))    
\end{lstlisting}
The argument \lstinline{momentOp 4} specifies the moment order $k=4$ and \lstinline{.map (localGate 2 block)} enlarges the Haar random distribution of the two-qubit gate of dimension $d=2^2$ into the four-qubit space. The moment operator for a layer of gates can be constructed using the example Lean code  \texttt{K4.k4\_moment} for $4$th moment operators.

\section*{Code availability}
The source code for \lstinline{lean-haar} is available at
\url{https://github.com/teng10/Lean-Haar}.

\begin{acknowledgments}
A class on Lean for Mathematics at EPFL in spring 2026 kickstarted our background to begin the project. We thank the main instructors: Viktor Kun\v{c}ak, Thomas Bourgeat, and Thomas Vidick for their teaching and discussions. YT is also grateful to Zo\"e Holmes for useful discussions and support on the freedom for this exploration. YT and ML acknowledge support from NCCR Spin funded by the SNF (Grant No.~565785). ML was hosted as an intern of the Summer@EPFL program.

\end{acknowledgments}

\section*{AI Usage Statement}
The authors thank Aristotle, Claude, and ChatGPT for writing most of the Lean code. We had many iterations using a combination of them to improve the definitions and modularity. We wrote the first paper drafts but Codex had changed the text significantly after which we checked that the rewriting aligns with our goal. We take the sole responsibility for the results communicated in the work. 

\appendix

\section{Experiences with Lean}\label{app:lean}

In this appendix, we describe our experiences developing
\texttt{lean-haar} with AI assistance. Throughout our project, we focus on three aspects of the formalization process: organizing modular components, checking proof dependencies, and checking that formal
definitions are the intended ones. As the AI tools have been rapidly changing, we expect some of the techniques we used and the difficulties we have encountered may be obsolete quickly.

We started our formalization project by writing blueprints for Schur-Weyl duality following the quantum information textbook~\citep{watrous2018theory}. The goal is to try to write Lean code in a modular way so that we follow the main proof ideas in Lean. However, we quickly encountered blocks and had to deviate from our blueprint. Schur-Weyl duality uses representation theory tools that were not available in the libraries we used when we began the project. During our project, Tau Ceti also developed representation theory infrastructure, including Schur-Weyl duality~\cite{tauceti2026repository}. We also tried a variety of AI tools to develop the missing representation theory results. In June 2026, Aristotle was the most capable of the tools we tried at writing Lean code autonomously and wrote the entire core Schur-Weyl Lean code, which deviated from our planned blueprint. Nevertheless, there are many different ways to define objects, and finding the most concise definitions has been tricky. The generated code also introduced redundant definitions and shorthands, which were difficult to identify and remove.  We went through iterations to clean up the definitions and theorem structures using additional LLM tools such as Gemini, Claude, and Codex. We found that asking Claude and Codex to review each other's proposals before implementation helped us iterate faster.

Throughout the development of the library, we made a deliberate effort to separate the abstract mathematical results from their concrete applications. In particular, we organized the representation theory results, Haar integration, and moment calculations into reusable modules, keeping application definitions and calculations separate. For instance, both quantum machine learning and classical shadows use the same second-moment theorems. We also sought to reuse existing definitions from Mathlib and Physlib wherever possible to facilitate compatibility with other formalization projects. Reviewing the AI-generated code requires following the dependencies introduced by the proofs and whether the definitions faithfully represented the intended physical quantities. Such review led us to identify issues that illustrate the importance of human interaction in autoformalization.

First, through iterative reviews of the AI-generated code, we found proof steps that relied on more than kernel checking~\footnote{To the best of our knowledge, the kernel was carefully written by humans but it can contain implementation bugs. For example, an AI-assisted purported disproof of the Collatz conjecture exploited a
\href{https://leodemoura.github.io/blog/2026-8-1-postmortem-for-kernel-soundness-bug-14576/}{soundness bug} that was later fixed.}. In the fourth-moment proof, \lstinline{native_decide} was used to prove finite facts about permutations of four elements. Unlike \lstinline{decide}, this tactic relies on compiled evaluation, so its correctness also depends on the compiler. We replaced these steps with \lstinline{decide} or proofs using existing Mathlib lemmas. We also added automated checks that flag the use of \lstinline{native_decide}, audit the axioms on which our results depend, and recheck proof terms with the Lean kernel. These checks ensure that the proofs depend only on the standard axioms \texttt{propext}, \texttt{Classical.choice},
and \texttt{Quot.sound}.

Second, our initial classical-shadow code described snapshots and weights without requiring them to define a physical measurement. The following two definitions are copied from that version, with surrounding parameter and namespace declarations omitted. Here \lstinline{ι} labels outcomes, $\Bbbk$ is the scalar field, \lstinline{V} is the vector space, and \lstinline{E} is a \lstinline{SnapshotEnsemble}.
\begin{lstlisting}
structure SnapshotEnsemble where
  weight : ι → $\Bbbk$
  snapshot : ι → Module.End $\Bbbk$ V

def outcomeWeight (ρ : Module.End $\Bbbk$ V) (x : ι) : $\Bbbk$ :=
  E.weight x * LinearMap.trace $\Bbbk$ V (ρ ∘ₗ E.snapshot x)
\end{lstlisting}

The structure records snapshot operators and weights, but does not connect them to a physical measurement. The resulting proofs do not correspond to the classical shadows. We later made this connection for the Haar construction using Physlib’s measurement definitions and Born probabilities. This experience showed us why reviewing the definitions is as important as reviewing the final theorem.

These experiences highlighted two distinct aspects of verification. First, we need to check the assumptions and computational mechanisms on which a formal proof relies, which can be monitored through automated checks. Second, we need to ensure that the formal statement accurately represents the intended physics problem. A formally correct proof can still prove a result weaker than the one originally intended. We found that identifying such discrepancies required familiarity with the underlying physics and iterative human review of the definitions and theorem statements.

\bibliography{references.bib}
\end{document}